\documentclass[11pt,letterpaper]{article}
\pdfoutput=1
\usepackage{jheppub}
\usepackage{bbm}
\usepackage{mathrsfs}
\usepackage{slashed}
\usepackage{caption}
\usepackage{epstopdf}
\usepackage[normalem]{ulem}
\usepackage[bottom]{footmisc}
\usepackage{subcaption}
\usepackage{bbold}
\usepackage{threeparttable}
\usepackage{booktabs}
\usepackage{changepage}
\usepackage[utf8]{inputenc}
\usepackage{dsfont}
\usepackage{changes}
\usepackage{grffile}
\usepackage{comment}
\usepackage{microtype}
 
\usepackage{graphicx}  
\usepackage{dcolumn}   
\usepackage{bm}        
\usepackage{amssymb}   
\usepackage{setspace}
\usepackage{amsmath, amssymb, setspace}
\usepackage{array}
\usepackage{booktabs}
\usepackage{caption}
\usepackage{indentfirst}
\usepackage{float}
\usepackage{lmodern}
\usepackage{multirow}
\usepackage{soul}
\usepackage[normalem]{ulem}
\usepackage{xcolor}
\usepackage{placeins}  
\newcommand{\aln}[1]{\begin{align}#1\end{align}}

\allowdisplaybreaks

\title{
Runaway Expansion of Unstable Q-Balls
}

\author[a]{Philip Lu,}
\author[a]{Kiyoharu Kawana,}
\author[a,b,c]{TaeHun Kim}

\affiliation[a]{School of Physics, Korea Institute for Advanced Study, Seoul 02455, Korea}
\affiliation[b]{International Center for Quantum-field Measurement Systems for Studies of the Universe and Particles, High Energy Accelerator Research Organization, Ibaraki 305-0801, Japan}
\affiliation[c]{The Institute for Gravitation and the Cosmos, The Pennsylvania State University, University Park, Pennsylvania 16802, United States of America}

\emailAdd{philiplu11@kias.re.kr}
\emailAdd{kkiyoharu@kias.re.kr}
\emailAdd{gimthcha@kias.re.kr}

\abstract{
The addition of a cubic scalar coupling to the standard Friedberg-Lee-Sirlin (FLS) model destabilizes the Q-ball and imposes a maximum charge for classically stable solutions. Despite the attractive nature of this new term, we show that these unstable FLS Q-balls exhibit exponentially growing field values and runaway soliton walls. The expansion is reminiscent of a first order phase transition, where in this case the cubic interaction makes the central region of the Q-ball have a negative energy density, below that of the surrounding vacuum. We identify the growing modes through spectral decomposition, which accurately describes the numerical results. Although the expansion continues in our simulations, a quartic term or gravitational effects could eventually stabilize these solitons. Unstable Q-balls formed in the early Universe could potentially fill all of space, and their high-energy collisions would presumably produce a gravitational wave background. 
}

\begin{document}

\vspace*{-33pt}
\maketitle
\raggedbottom

\section{Introduction}\label{sec:intro}

Non-topological solitons are localized bound states of a charged field, stabilized against decay by a conserved charge~\cite{Rosen:1968mfz}. Two archetypal realizations of scalar solitons are the Coleman Q-ball~\cite{Coleman:1985ki} and the Friedberg-Lee-Sirlin (FLS) model~\cite{Friedberg:1976me}, both of which can grow to macroscopic dimensions and are described by classical field equations. In the Coleman Q-ball, a single complex scalar is bound by its own self-interaction, whereas the FLS Q-ball is bound through another real scalar field. Other variants modify these basic models, for instance by gauging the $U(1)$ symmetry~\cite{Lee:1988ag}, by realizing the charged field as a supersymmetric flat direction~\cite{Kusenko:1997zq,Kusenko:1997si}, or by replacing it with fermions as in Fermi-balls~\cite{Hong:2020est}. In this paper, we focus on the FLS model, referring to it exclusively as a ``Q-ball''. 

The minimal realization of the FLS Q-ball has two scalar fields: a complex field which carries a conserved charge and a real field with a symmetry-breaking potential. Through their repulsive quartic interaction, the complex field acquires mass in the true vacuum of the real field, resulting in a mutually-sustained soliton composed of a localized clump of charge of the complex field and a false vacuum of the real field. Reference~\cite{Hamada:2024pbs} then considered the addition of a cubic term to the standard FLS Lagrangian as a minimal renormalizable extension. This new attractive interaction destabilizes large Q-balls, resulting in a maximum stable charge. In this work, we explore the time evolution of unstable FLS Q-balls beyond the charge limit. Contrary to expectations, the attractive force does not lead to collapse, but instead the instability causes the soliton to unceasingly expand. Analogous behavior has been observed for modified Coleman Q-ball models in which the vacuum outside is metastable, with similar maximum stable charge limits. In these cases, the unstable Q-balls are presumed to expand and cover all space~\cite{Kusenko:1997hj,Metaxas:2000qf,Pearce:2012jp}, and the resulting phase transition can generate a gravitational wave background~\cite{Croon:2019rqu}.

Macroscopic Q-ball models span a wide mass range~\cite{Lee:1986ts} and could play important roles in astrophysics and cosmology. For example, they can act as soliton stars with distinct behavior from normal baryonic stars~\cite{DiPrisco:1991jb,Seidel:1991zh,Lee:1991ax}. In addition, Q-balls and non-topological solitons in general have been proposed as dark matter candidates~\cite{Ansari:2023cay,Kawana:2022lba,Bai:2022kxq} which could seed supermassive black holes~\cite{McDonald:2025rfm}. Compared to primordial black holes, they are relatively less compact and are thus less affected by accretion constraints~\cite{Kim:2025gck}. Contrary to these previous examples in the literature, unstable Q-balls considered here are not bound states surrounded by physical vacuum, but expand indefinitely into that vacuum. Instead of behaving as star-like bound states or contributing to dark matter, these Q-balls leave unique but potentially disastrous cosmological imprints. On the other hand, their anomalous behavior opens the pathway for radically new phenomenology.

The paper is organized as follows. In Sec.~\ref{sec:qball}, we first review the stable Q-ball model, then qualitatively explain the instability and derive an analytic formula for the late-time behavior of unstable Q-balls. In Sec.~\ref{sec:discussion}, we discuss the results of the numerical simulation and their interpretation. Finally, we summarize our conclusions in Sec.~\ref{sec:Conclusion}. 

Throughout the paper, we use the mostly negative signature for the
metric $\eta_{\mu\nu}=\mathrm{diag}(+,-,-,-)$. 

\section{Q-Ball Instability}\label{sec:Q ball}
\label{sec:qball}

We review the effects of an additional attractive cubic interaction in the FLS Lagrangian considered in Ref.~\cite{Hamada:2024pbs}. Then, we discuss the origin of the instability and derive an analytical model of the expansion through spectral decomposition of the complex field.

\subsection{Lagrangian with Attractive Potential} \label{ssec:Lagrangian}

We consider the FLS Q-ball consisting of kinetic and potential terms for a real scalar $\chi$ and a complex scalar $\Phi$,
\begin{align}
\label{eq:lagrangian}
 \mathcal{L}= \frac{1}{2}(\partial_\mu \chi)^2 + |\partial_\mu \Phi|^2 -V(\chi,\Phi)~.
\end{align}
Following Ref.~\cite{Hamada:2024pbs}, we include a renormalizable cubic term in the potential along with the usual symmetry-breaking $\chi$ potential and quartic interaction term,
\begin{align}
 V(\chi,\Phi)& = U(\chi) + \Lambda \chi |\Phi|^2 + \kappa \chi^2 |\Phi|^2~. 
\end{align}
Setting $\Lambda=0$ reduces this Lagrangian to that of the classic FLS Q-ball~\cite{Friedberg:1976me}. Increasing the strength of this coupling changes the Q-ball radius and imposes a maximum stable charge. The $\chi$ potential
\begin{align}
 U(\chi) &= \frac{\lambda}{4!} (\chi^2 - v^2)^2 \label{eq:Uchi}
\end{align}
results in the vacuum expectation value (VEV) $\chi=v$ of the true vacuum (TV) outside of the Q-ball, and induces masses for both fields,
\aln{
m_\Phi^2 = \Lambda v + \kappa v^2~,\quad m_\chi^2 = \frac{\lambda}{3} v^2~.
}
The potential destabilization of the TV by the cubic interaction term and its possible resolutions are discussed in Appendix~\ref{sec:truevac}.

From the Lagrangian~\eqref{eq:lagrangian}, the equations of motion (EOM) of the two fields are
\begin{subequations}
\begin{align}
    &\frac{1}{r^2} \frac{\partial}{\partial r} \left(r^2 \frac{\partial \chi}{\partial r} \right) - \frac{\partial^2 \chi}{\partial t^2} - \frac{dU(\chi)}{d\chi} - \Lambda |\Phi|^2 - 2 \kappa \chi |\Phi|^2 = 0 \, , \\
    &\frac{1}{r^2} \frac{\partial}{\partial r} \left(r^2 \frac{\partial \Phi}{\partial r} \right) - \frac{\partial^2 \Phi}{\partial t^2} - (\Lambda \chi + \kappa \chi^2) \Phi = 0 \, , 
\end{align} \label{eq:EOM}%
\end{subequations}
where we assume spherical symmetry, $\chi = \chi(r, t)$ and $\Phi = \Phi(r, t)$. For stable Q-balls, the ground state is further assumed to be a stationary configuration such that $\chi = \chi(r)$ and $\Phi = \phi(r) e^{-i \omega t} /\sqrt{2}$, reducing to the time-independent EOM
\begin{subequations}
\begin{align}
    &\frac{1}{r^2} \frac{d}{dr} \left(r^2 \frac{d\chi}{dr} \right) - \frac{dU(\chi)}{d\chi} - \frac{\Lambda}{2} \phi^2 - \kappa \phi^2 \chi = 0~, \\
    &\frac{1}{r^2} \frac{d}{dr} \left(r^2 \frac{d\phi}{dr} \right) + \omega^2 \phi - (\Lambda \chi + \kappa \chi^2) \phi = 0~.
\end{align}
\label{eq:QballEOM}%
\end{subequations}
The symmetries of these equations allow us to fix the parameter space to $Q>0,\omega>0, \chi(\infty) = +v$, with $\Lambda$ taking positive or negative values~\cite{Hamada:2024pbs}. Then, an approximate classical solution for stable Q-balls is found to be~\cite{Friedberg:1976me,Hamada:2024pbs}
\begin{align}
    \chi(r) \simeq 
    \begin{cases}
		-\frac{\Lambda}{2\kappa} & r < R_\Lambda \\
        -\frac{\Lambda}{2\kappa}+\left(v+\frac{\Lambda}{2\kappa}\right)\left[1-e^{-m_\chi(r-R_\Lambda)}\right] & r > R_\Lambda
    \end{cases}
    \, , \qquad
    \phi(r) \simeq
    \begin{cases}
        \phi_0 \frac{\sin \omega_\Lambda r}{\omega_\Lambda r} & r < R_\Lambda \\
        0 & r > R_\Lambda
    \end{cases}.\label{eq:thickwall}
\end{align}
Here, the effect of the cubic coupling $\Lambda$ is to shift $\omega \xrightarrow{} \omega_\Lambda = \sqrt{\omega^2 + \Lambda^2/4\kappa}$, and correspondingly change the radius $R = \pi/\omega \xrightarrow{} R_\Lambda = \pi/\omega_\Lambda$. With this stationary form, the conserved $U(1)$ charge $Q$ is calculated to be
\begin{equation}
    Q = i \int d^3 x (\Phi^\dagger \partial_0^{} \Phi - \partial_0^{}\Phi^\dagger \Phi) =  4\pi \omega \int^\infty_0 r^2 dr \, \phi^2(r) \simeq \frac{2\pi^2 \phi_0^2 \omega}{\omega_\Lambda^3}~.
    \label{eq:Qthinwall}
\end{equation}

\subsection{Origin of Q-ball Instability and Expansion}
\label{ssec:qballexpansion}

To see the source of the Q-ball instability, we calculate the energy of a stable configuration by first computing the energy functional and then minimizing it with respect to the Lagrange multiplier $\omega$. Following Ref.~\cite{Hamada:2024pbs}, the combination of the kinetic, gradient, potential, and interaction terms gives the total energy functional of the Q-ball as
\begin{align}
    E &= \int d^3 x \left(\frac{1}{2}\dot{\chi}^2+\frac{1}{2}(\nabla \chi)^2+|\dot{\Phi}|^2+|\nabla \Phi|^2+U(\chi)
    +\Lambda \chi |\Phi|^2+\kappa\chi^2|\Phi|^2\right) \nonumber \\
    &= 4\pi \int_0^\infty dr r^2 \left(\frac{1}{2} \chi'(r)^2 + \frac{1}{2}\phi'(r)^2+\frac{\omega^2}{2}\phi^2 + U(\chi)
    +\frac{1}{2}(\Lambda\chi +\kappa \chi^2)\phi^2\right) \, ,
    \label{eq:stationaryenergy}
\end{align}
where the last line uses the stationary configuration. To evaluate this integral and subsequent integrals in this section, we use the approximate stable solution of Eq.~\eqref{eq:thickwall}. First, we separately evaluate each component of the energy, starting with the condensation contribution 
\aln{
E_\phi^{}:=4\pi \int_0^{\infty} drr^2\left(\frac{1}{2}\phi'(r)^2+\frac{\omega^2}{2}\phi^2+\frac{1}{2}(\Lambda\chi +\kappa \chi^2)\phi^2
\right)=\omega Q~,
}
which shows that a $\phi$ particle has an effective energy $\omega$ in the condensate. Next, the volumetric energy from the false vacuum~(FV) region inside the Q-ball is
\aln{
E_{V}^{}:=4\pi \int_0^{R_\Lambda^{}} drr^2U(\chi)
=\frac{\lambda\pi}{18}R_\Lambda^3\left(\frac{\Lambda^2}{4\kappa^2}-v^2\right)^2~.
}
The surface energy of $\chi$ as it transitions from the FV value inside the soliton to the TV outside is given by
\aln{
\label{chi surface}
E_\chi^{}:=4\pi \int_{R_\Lambda^{}}^{\infty} drr^2 \left(\frac{1}{2}\chi'(r)^2+U(\chi)\right)
=\frac{2\pi v^2}{m_\chi^{}}\left[a_1^{}(m_\chi^{}R_\Lambda)^2+a_2^{}(m_\chi^{}R_\Lambda)+a_3^{}
\right]~,
}
where
\begin{align}
\begin{split}
\label{eq:surfcoeff}
    a_1= x^2-\frac{1}{3}x^3+\frac{1}{16}x^4 \, , 
    \quad 
    a_2= x^2-\frac{2}{9}x^3+\frac{1}{32}x^4 \, , 
    \quad 
    a_3= \frac{1}{2}x^2-\frac{2}{27}x^3+\frac{1}{128}x^4   
\end{split}
\end{align}
with $x=1+\frac{\Lambda}{2\kappa v}$. 

By combining these components, the total energy is obtained as
\aln{
E=E_\phi^{}+E_V^{}+E_\chi^{}=\omega Q+\frac{\lambda\pi}{18}R_\Lambda^3\left(\frac{\Lambda^2}{4\kappa^2}-v^2\right)^2+\frac{2\pi v^2}{m_\chi^{}}\left\{a_1^{}(m_\chi^{}R_\Lambda^{})^2+a_2^{}(m_\chi^{}R_\Lambda^{})+a_3^{}
\right\}~. \label{eq:totenergystable}
}
To find the stable configuration, we then minimize the total energy with respect to $\omega$,
\begin{equation}
\label{eq:dEdomega}
    \frac{dE}{d\omega} = Q - \frac{\lambda \pi^4 \omega}{6\omega_\Lambda^5}\left(\frac{\Lambda^2}{4\kappa^2}-v^2\right)^2 +\frac{\partial E_\chi^{}}{\partial \omega}
    = 0~.
\end{equation}
For the standard FLS Lagrangian in the absence of the new cubic term, $\omega_\Lambda \xrightarrow{} \omega$, there is always a real value of $\omega$ that solves this equation. However, the cubic interaction term imposes an upper limit on the size of the latter two terms so that there is no solution above a maximum charge $Q_{\rm max}$. In the thin-wall limit, the surface energy can be neglected and the resulting maximum charge is
\begin{equation}
    Q_{\rm max} \simeq \frac{128 \pi^4 \kappa^2 \lambda}{75\sqrt{5} \Lambda^4}  \left(\frac{\Lambda^2}{4\kappa^2} - v^2 \right)^2~,
    \label{eq:Qmaxthinwall}
\end{equation}
with the corresponding critical value of $\omega$ at $Q_{\rm max}$ being $\omega_c^{}=|\Lambda|/(4\sqrt{\kappa})$.

Beyond $Q_{\rm max}$, there is no real $\omega$ that solves Eq.~\eqref{eq:dEdomega} in the thin-wall limit. However, solutions exist in the complex domain, motivating us to introduce a complex frequency $\omega$ to describe the nonstationary evolution. We further decompose it into two real variables $\omega_R$ and $\omega_I$ as $\omega = \omega_R + i \omega_I$. For $\Phi \propto e^{-i \omega t}$, $\omega_R$ describes the phase evolution while $\omega_I$ gives exponential growth or suppression of the field value. Due to $\omega_I$, the field configuration is no longer stationary so we now allow time and radial dependencies. The complex field $\Phi$ is then written in the form of
\begin{equation}
\label{eq:growingPhi}
    \Phi = \dfrac{\phi(r,t)}{\sqrt{2}}e^{\int(-i\omega_R + \omega_I)\, dt}~,
\end{equation} 
where the time dependence of $\phi(r,t)$ reflects the change in the normalized profile, separate from the overall amplitude growth. In Sec.~\ref{sec:discussion}, we present the results of our numerical simulations verifying this exponential growth behavior and accompanying spatial expansion.

The expansion behavior can be understood as an effective inversion of the false and true vacua due to the attractive cubic coupling. We can illustrate this by evaluating the energy density at the center of the Q-ball with $Q=Q_{\rm max}$ in the thin-wall limit. By evaluating the integrand of Eq.~\eqref{eq:stationaryenergy} at $r=0$ and dropping the vanishing gradient terms, the total energy density at the center is obtained as
\begin{align}
\rho(r = 0) &= \frac{\omega^2}{2}\phi^2+U(\chi)+\frac{\Lambda}{2}\chi \phi^2+\frac{\kappa}{2}\chi^2 \phi^2 \nonumber \\
&= -\frac{3}{2}\omega_c^2\phi_0^2+\frac{\lambda}{4!}\left(\frac{\Lambda^2}{4\kappa^2}-v^2\right)^2~,
\end{align}
where in the second line we used Eq.~\eqref{eq:Uchi} and $\chi = -\Lambda/2\kappa$ and $\phi = \phi_0$ from Eq.~\eqref{eq:thickwall}. Further evaluating $\phi_0$ through $\omega_c = |\Lambda|/(4\sqrt{\kappa})$ and Eqs.~\eqref{eq:Qthinwall} and \eqref{eq:Qmaxthinwall}, we have
\begin{equation}
\rho(r = 0) = \left(- \frac{\pi^2}{40} +\frac{1}{24} \right) \lambda \left(\frac{\Lambda^2}{4\kappa^2}-v^2\right)^2 < 0 \, ,
\end{equation}
which is manifestly negative.

On the other hand, regions outside and sufficiently far from the Q-ball have $\Phi = 0$ and $\chi = v$, and hence vanishing energy density. These two ``vacuum'' regions are separated by the transition region which has positive energy density through the gradient energy contributions. Therefore, the spatial energy distribution resembles a typical first order phase transition, where a more stable region with lower energy density is separated from the less stable external region, by a wall carrying a positive energy. 
For $Q\gtrsim Q_{\rm max}$, the unstable Q-ball becomes an effective ``truer'' vacuum (although we will consistently call it the FV) that expands into the TV with $\chi=v$. The growth behavior explained in later sections is then roughly analogous to a ``reverse phase transition''. A negative energy contribution is then necessary to sustain the runaway expansion while conserving the total energy.\footnote{We note that a negative central energy density is not a sufficient condition to trigger the expansion. Indeed, by continuity, even classically stable Q-balls with charge sufficiently close to $Q_{\rm max}$ have a negative central energy density. Stability of a Q-ball is determined by the energy functional in Eq.~\eqref{eq:totenergystable}, depending on whether it produces a restoring force against radial perturbations.
}

Such negative energy regions can be formed inside Q-balls with sufficiently large charge. Cosmologically, these could be formed by a first order phase transition initiated by $\chi$, which traps $\Phi$ into the FV region. Given the right initial conditions and model parameters, these $\Phi$ condensates could exceed the maximum stable charge, fulfilling the requirements for the phase transition to effectively reverse. Such cosmological formation scenarios may involve an initial phase transition which produces Q-balls, reaching a turning point after sufficient charge has accumulated, which then drives the reverse phase transition. We leave the exploration of these cosmological aspects to future work and focus on the instability analysis here.

\subsection{Comparison with Unstable Fermi-balls}

The modified FLS Lagrangian Eq.~\eqref{eq:lagrangian} resembles that of the Fermi-ball model investigated in Refs.~\cite{Hong:2020est,Kawana:2021tde,Kawana:2022lba,Lu:2022jnp,Xie:2024mxr}, where there is a Dirac fermion $\psi$ instead of $\Phi$:
\begin{equation}
    \mathcal{L} = \frac{1}{2}\partial_\mu \chi \partial^{\mu} \chi - U(\chi) + \bar{\psi} i \slashed{\partial}\psi - y_\chi^{} \chi \bar{\psi}\psi~.
\end{equation}
In order to form Fermi-balls, the population of $\psi$ is assumed to be asymmetric and the scalar $\chi$  plays a similar role in triggering a first order phase transition as well as mediating the cubic force. Depending on the parameter values, the Fermi-balls formed in the FV pockets may survive as long-lived dark matter remnants or collapse to black holes due to an instability induced by the cubic force. 

However, there are crucial differences between these models that cause unstable Fermi-balls to contract and unstable Q-balls to expand. For Q-balls, $\Phi$ is a boson which is allowed to take a large number density at the center, resulting in a large field value and consequent strong negative energy contribution. But for Fermi-balls, $\psi$ is a fermion subject to the exclusion principle, which suppresses the buildup of a large central density through degeneracy pressure. Moreover, unlike the fermion with dispersion relation $E_k^2 = k^2 + y_\chi^2 \chi^2$, the scalar field can take a negative squared frequency $\omega_k^2 = k^2 + \Lambda \chi + \kappa \chi^2$, allowing for tachyonic growth. This instability allows the scalar field to develop a large amplitude and a correspondingly large negative interaction energy. The different dependence of the conserved charge on the fields also plays an important role during the expansion. Once pair annihilation has depleted the antifermion population inside a Fermi-ball, the conserved charge reduces to the fermion number, $Q_\psi = N_\psi = \int d^3 x \, n_\psi$. Therefore, even if a Fermi-ball were to expand, the fermion number density would decrease inversely with its volume. For Q-balls on the other hand, the conserved charge is given by $Q = 2\omega_R \int d^3 x \, |\Phi|^2$, where $\omega_R$ is the average phase frequency defined in Eq.~\eqref{eq:omegaRavg}. Consequently, as $\omega_R \rightarrow 0$, the scalar field amplitude can continue to grow despite the volumetric expansion, sustaining the negative interaction energy.

\subsection{Spectral Analysis}
\label{ssec:spectral}

We analyze the growth behavior and Q-ball profile using spectral decomposition. Deep inside the Q-ball, the large amplitude of $\Phi$ pins $\chi \simeq -\Lambda/2\kappa$ via Eq.~\eqref{eq:EOM}. We can solve the $\Phi$ EOM in the limit that the Q-ball is infinitely large, such that the radius is much larger than the corresponding wavelength of the modes of the spectral decomposition. This approximation greatly simplifies the analysis by setting $\chi$ to be a constant background field throughout all space, resulting in a continuous spectrum of plane-wave solutions. Therefore, the mode expansion of $\Phi$ is 
\aln{\label{Fourier}
\Phi(\mathbf{x},t)=\int \frac{d^3k}{(2\pi)^3}e^{i\mathbf{k}\cdot \mathbf{x}}\tilde{\Phi}_k^{}(t)=\frac{1}{2\pi^2}\int_0^{\infty}dkk^2\tilde{\Phi}_k^{}(t)\frac{\sin (kr)}{kr}~,
}
where we have assumed spherical symmetry at the second equality. The corresponding EOM for $\tilde{\Phi}_k^{}(t)$ is 
\aln{
\ddot{\tilde{\Phi}}_k^{}(t)=-\omega_k^2\tilde{\Phi}_k^{}(t)~,
}
where $\mu_c^{}=2\omega_c^{}$ and $\omega_k^2=k^2-\mu_c^2$. 

For given initial conditions $\tilde{\Phi}_k^{}(0)$ and $\dot{\tilde{\Phi}}_k^{}(0)$, the time-dependent amplitudes can be solved as 
\aln{\label{solutions}
\tilde{\Phi}_k^{}(t)&=\tilde{\Phi}_k^{}(0)\cos(\omega_k^{}t)+\dot{\tilde{\Phi}}_k^{}(0) \, \frac{\sin(\omega_k^{}t)}{\omega_k^{}}
\\
&=A_k^{}e^{i\omega_k^{}t}+B_k^{}e^{-i\omega_k^{}t}~,
}
where
\aln{\label{A and B}
A_k^{}=\frac{1}{2}\left(\tilde{\Phi}_k^{}(0)+\frac{\dot{\tilde{\Phi}}_k^{}(0)}{i\omega_k^{}}\right)~,\quad 
B_k^{}=\frac{1}{2}\left(\tilde{\Phi}_k^{}(0)-\frac{\dot{\tilde{\Phi}}_k^{}(0)}{i\omega_k^{}}\right)~.
}
When $k<\mu_c^{}$, $\omega_k$ becomes imaginary and we take the negative-imaginary root $\omega_k = - i \sqrt{\mu_c^2 - k^2}$ so that $A_k$ represents growing modes and $B_k$ represents decaying modes. By assuming that the Q-ball initially has a uniform phase rotation $\dot{\tilde{\Phi}}_k^{}(0)=-i\omega_{R,0}^{}\tilde{\Phi}_k^{}(0)$ with $\omega_{R,0}^{}>0$, Eq.~(\ref{A and B}) becomes 
\aln{
A_k^{}&=\frac{1}{2}\left(1-\frac{\omega_{R,0}^{}}{\omega_k^{}}\right)\tilde{\Phi}_k^{}(0)~,\quad B_k^{}=\frac{1}{2}\left(1+\frac{\omega_{R,0}^{}}{\omega_k^{}}\right)\tilde{\Phi}_k^{}(0)~,
}
where the Fourier mode amplitudes can be computed as
\aln{
\tilde{\Phi}_k^{}(0)&=4\pi \int_0^{\infty}drr^2\Phi(r,0) \, \frac{\sin(kr)}{kr}
\equiv M_k~.
}
Since the growing modes with $k\xrightarrow[]{}0$ have the largest exponent, the late time behavior is well captured by approximating $M_k\xrightarrow{}M_0=4\pi\int_0^{\infty} dr\,r^2 \Phi(r,0)$.

\begin{figure}[t]
    \centering
    \includegraphics[width=0.98\linewidth]{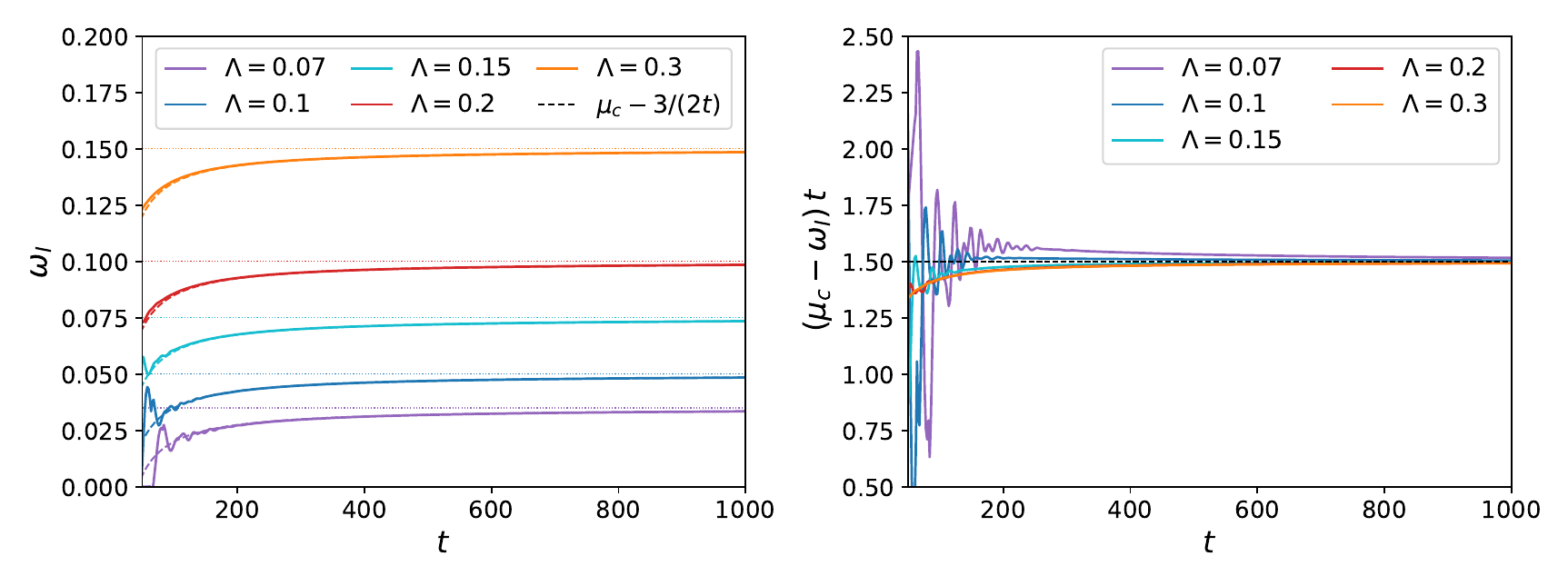}
    \caption{Exponential growth rate $\omega_I(t)$ at the Q-ball center $r=0$ for varying values of $\Lambda=0.07$--$0.3$ corresponding to models A1--A5 in Tab.~\ref{tab:runs}. \textbf{Left:} Asymptotic increase towards $\omega_I\xrightarrow{}\mu_c$ (dotted lines) with the numerical behavior (solid lines) compared against the analytic $\mu_c-3/(2t)$ (dashed) behavior showing good agreement at late times. \textbf{Right:} Detailed comparison of the numerical (solid lines) growth rate against the asymptotic behavior (dashed line), drawn by $(\mu_c - \omega_I) t$.
    }
    \label{fig:omegai}
\end{figure}
Using these relations, we can derive the growth exponent at the origin $r=0$ by integrating over the spectral modes as $k\xrightarrow{} 0$.
By neglecting the oscillating and decaying modes, we have the late time approximation
\begin{align}
    \Phi(0,t) &\simeq \frac{1}{2\pi^2}\int_0^{\mu_c^{}} dk\, k^2 A_k e^{|\omega_{k}|t} \nonumber \\
    &\simeq \frac{A_0}{2\pi^2}\int_0^{\mu_c} dk\, k^2\, e^{\left(\mu_c-k^2/2\mu_c+\ldots\right)t} \nonumber \\
    &\simeq \frac{A_0}{2\pi^2}\, e^{\mu_c t}\left[\frac{\sqrt{\pi}}{4}\left(\frac{2\mu_c}{t}\right)^{3/2}\mathrm{erf}\!\left(\sqrt{\frac{\mu_c t}{2}}\right)-\frac{\mu_c^2}{t}\,e^{-\mu_c t/2}\right]~. \label{eq:Phi0t}
\end{align}
In the second line, we approximated $A_k \simeq A_0$, as the exponential in the integrand at late times becomes sharply peaked at $k = 0$.

By comparing Eq.~\eqref{eq:Phi0t} with Eq.~\eqref{eq:growingPhi}, the leading behavior at late times is obtained as $\omega_{I}(t) \xrightarrow{}\mu_c - \frac{3}{2t}$ such that $\Phi(0,t) \propto e^{\int \omega_I dt} = e^{\mu_c t}/t^{3/2}$. As shown in Fig.~\ref{fig:omegai}, the numerical growth behavior conforms reasonably well to this analytical estimation.

\begin{figure}[t]
    \centering
    \includegraphics[width=0.98\linewidth]{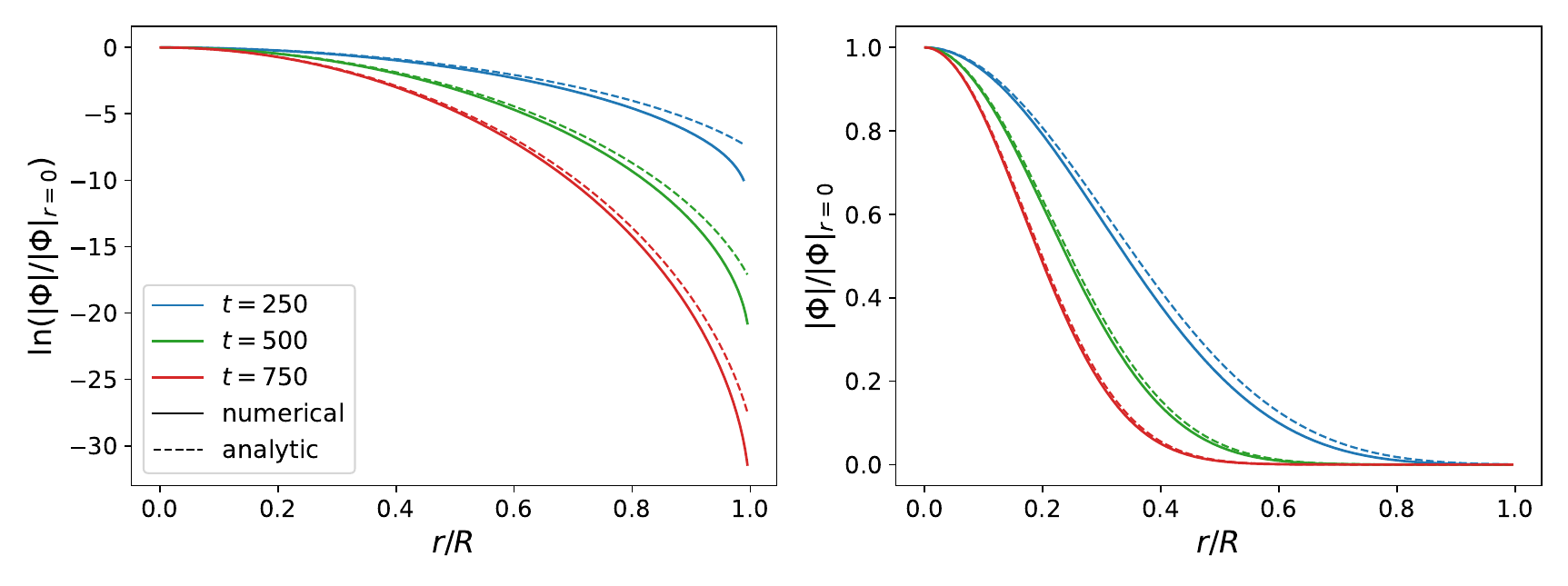}
    \caption{$\Phi$ profile for the fiducial A2 model of Tab.~\ref{tab:runs} with $\Lambda=0.1$ at time slices $t=250$ (blue), $t=500$ (green), and $t=750$ (red), comparing numerical results (solid line) with the analytic approximation of Eq.~\eqref{eq:analyticphiprofile} on logarithmic (left) and linear (right) vertical axes. The amplitude of the analytic expression at $r=0$ is normalized to the numerical result at each time.
    }
    \label{fig:besselprofiletimes}
\end{figure}

Next, the time dependent profile $\Phi(r,t)$  away from the boundary can be approximated by integrating this spectral expansion directly. 
Putting Eq.~(\ref{solutions}) into Eq.~(\ref{Fourier}), we obtain
\aln{
\Phi(r,t) &= \frac{1}{2\pi^2}\int_0^\infty dkk^2\frac{\sin(kr)}{kr}\left(\cos(\omega_k^{}t)-i\omega_{R,0}^{}\frac{\sin(\omega_k^{}t)}{\omega_k}\right)\tilde{\Phi}_k^{}(0) \nonumber \\
&\approx M_0^{}\left[\partial_t^{}G(r,t)-i\omega_{R,0}^{}G(r,t)\right]~,
\label{eq:approximateprofile}
}
where we approximated $\tilde{\Phi}_k^{}(0) \approx M_0^{}$, with
\aln{G(r,t)=\frac{1}{2\pi^2}\int_0^\infty dkk^2\frac{\sin(kr)}{kr}\frac{\sin(\omega_k^{}t)}{\omega_k^{}}~
}
being the retarded Green's function. We directly evaluate this function by using the formula
\aln{
\int_0^{\infty}dk\cos(kr)\frac{\sin(t\sqrt{k^2+m^2})}{\sqrt{k^2+m^2}}=\frac{\pi}{2}J_0^{}(m\sqrt{t^2-r^2})\Theta(t-r)~,
}
where $J_0^{}(x)$ is the zeroth order Bessel function of the first kind. Replacing $m\rightarrow i\mu_c^{}$, we have
\begin{equation}
\begin{split}
G(r,t)&=-\frac{1}{2\pi^2r}\partial_r^{}\int_0^{\infty}dk\cos(kr)\frac{\sin(\omega_k^{}t)}{\omega_k^{}}=-\frac{1}{4\pi r}\partial_r^{}\left[I_0^{}(\mu_c^{}\sqrt{t^2-r^2})\Theta(t-r)\right]
\\
&=\frac{\delta(t-r)}{4\pi r}+\frac{\mu_c^{}}{4\pi}\frac{I_1^{}(\mu_c^{}\sqrt{t^2-r^2})}{\sqrt{t^2-r^2}}\Theta(t-r)~,
\end{split}
\end{equation}
where $I_0^{}(z)=J_0^{}(iz)$ is the zeroth order modified Bessel function of the first kind, and we have used  $I_0^{'}(z)=I_1^{}(z)$ and $I_0^{}(0)=1$. 

Since the spectral decomposition assumed a spatially infinite FV, the approximation naturally breaks down near $R(t)$ where the transition to the TV occurs. Therefore, the analytic profile derived here is valid only for the inner region of the Q-ball $r\ll R(t)$ away from the wall. For this region, the Green's function term proportional to $\delta (t-r)$ can be dropped, and the profile becomes 
\begin{align}
\begin{split}
\label{eq:analyticphiprofile}
    \Phi(r,t) \approx \frac{M_0^{} \mu_c}{4\pi}\left(\frac{\mu_c^{} t I_2(\mu_c\sqrt{t^2-r^2})}{t^2-r^2}- \frac{i\omega_{R,0}I_1(\mu_c \sqrt{t^2-r^2})}{\sqrt{t^2-r^2}}\right)\quad \text{for }r<t~,
\end{split}
\end{align}
where we have used $\frac{d}{dz}\frac{I_1^{}(z)}{z}=I_2^{}(z)/z$. 

\begin{figure}[t]
    \centering
    \includegraphics[width=0.98\linewidth]{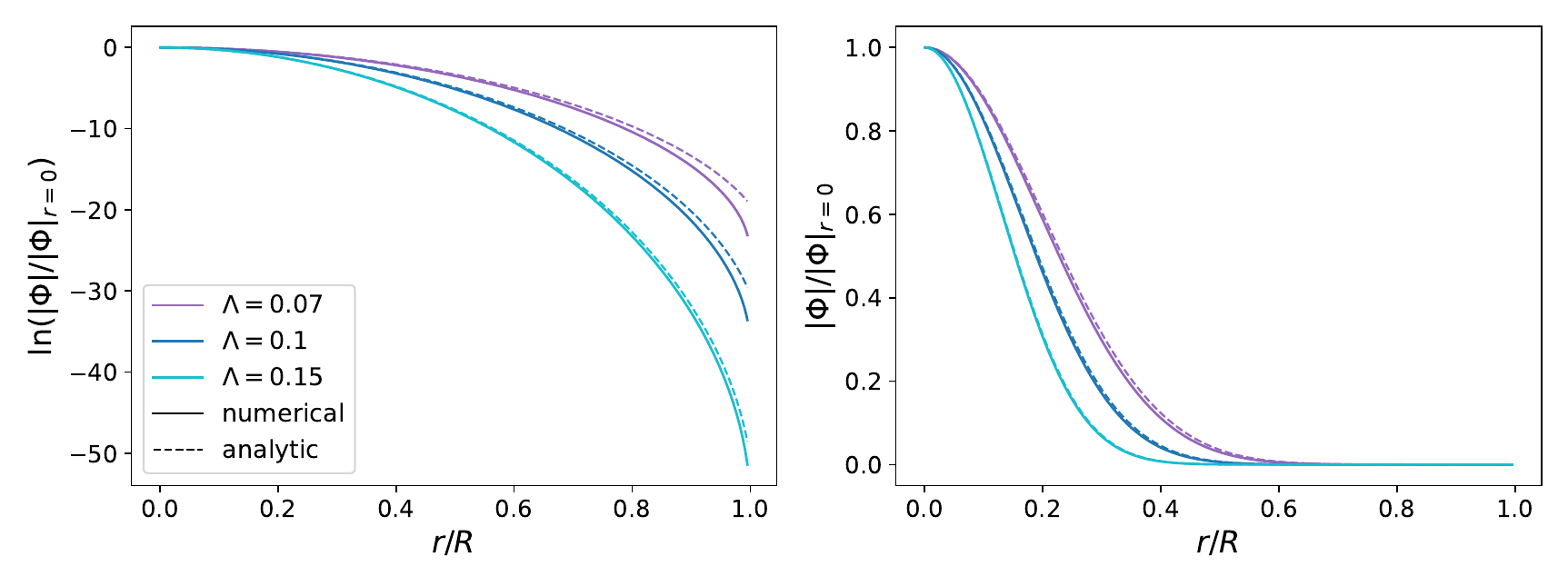}
    \caption{$\Phi(r,t)$ profile for the A1--A3 runs in Tab.~\ref{tab:runs} with $\Lambda=0.07$ (purple), $\Lambda=0.1$ (blue), and $\Lambda=0.15$ (cyan) at fixed time $t=800$, comparing numerical results (solid) with the analytic approximation of Eq.~\eqref{eq:analyticphiprofile} (dashed) on logarithmic (left) and linear (right) axes. The amplitude of the analytic expression at $r=0$ is normalized to the numerical result for each model.}
    \label{fig:besselprofilelambda}
\end{figure}
In Figs.~\ref{fig:besselprofiletimes} and~\ref{fig:besselprofilelambda}, we show this analytical profile against the numerical results, which shows a reasonably accurate fit for most cases. The deviation from the numerical result depends on the value of $\Lambda$, and becomes smaller for later times and regions away from the boundary.
This is because the approximations of an infinite FV region and of the large wavelength limit break down near the finite-radius wall and at early times, before the $k\xrightarrow[]{}0$ modes have outgrown the rest of the spectrum. At late times, the analytic and numerical profiles converge as the radius expands and the fastest growing modes with $k\xrightarrow{}0$ dominate. 

These remarks suggest that the existence of growing modes is related to the stability of the Q-ball. Roughly, we can compare the half wavelength (first node) of the slowest growing mode ($k\xrightarrow{}\mu_c$) to the radius of a marginally stable Q-ball. In the thin-wall regime, $\omega_c=|\Lambda|/(4\sqrt{\kappa})$ at $Q=Q_{\rm max}$ and the corresponding radius $\pi/\omega_\Lambda$ is then comparable to the size of the slowest growing mode,
\begin{equation}
    \frac{\pi}{\omega_\Lambda} = \frac{2\pi}{\sqrt{5}\mu_c} \simeq \frac{\pi}{\mu_c}~. \label{eq:pioveromegaLambda}
\end{equation}
Although the actual growth solutions will be non-trivially affected by the boundary, Eq.~\eqref{eq:pioveromegaLambda} suggests that the point of instability can be viewed as when the Q-ball becomes large enough to contain growing modes.

\begin{table}[t]
\centering
\begin{tabular}{lcccc}
\hline
Run & $\Lambda$ & $\lambda$ & $Q$ & $Q/Q_{\rm max}$ \\
\hline
A1 & 0.07 & 1    & $1.42\times10^{7}$ & 4.6  \\
A2 & 0.10 & 1    & $3.39\times10^{6}$ & 4.6  \\
A3 & 0.15 & 1    & $6.66\times10^{5}$ & 4.6  \\
A4 & 0.20 & 1    & $2.09\times10^{5}$ & 4.6  \\
A5 & 0.30 & 1    & $4.02\times10^{4}$ & 4.6  \\
\hline
B1 & 0.10 & 1    & $7.92\times10^{5}$ & 1.07 \\
B2 & 0.10 & 1    & $1.48\times10^{6}$ & 2.0  \\
B3 & 0.10 & 1    & $1.36\times10^{7}$ & 18   \\
\hline
C1 & 0.10 & 0.1  & $3.39\times10^{5}$ & 4.6  \\
C2 & 0.10 & 10   & $3.39\times10^{7}$ & 4.6  \\
\hline
\end{tabular}
\caption{Parameters used for each simulation run. All runs use $L = 1100$, $\Delta r = 1/64$, $\Delta t = 0.04\Delta r$, with initial rotation frequency $\omega_{R,0} = 0.025$, and end at $t_{\rm end} = 1000$ (see App.~\ref{sec:numerical} for numerical details). $Q$ is the charge of the initial configuration and $Q_{\rm max}$ the thin-wall maximum charge value of Eq.~\eqref{eq:Qmaxthinwall}. 
}
\label{tab:runs}
\end{table}

\section{Discussion}
\label{sec:discussion}

The model parameters for our simulations are listed in Tab.~\ref{tab:runs}, reflecting variation over the dimensionless parameters $\Lambda$, $Q/Q_{\rm max}$, and $\lambda$ (see App.~\ref{sec:dimlessunits} for definitions). Every simulation run resulted in the same kind of growth instability, whose late-time behavior is in alignment with the analytic solution of Sec.~\ref{ssec:spectral}. In order to test the threshold of instability, we ran simulations with incrementally increasing $Q/Q_{\rm max}$ while fixing $\Lambda=0.1$ and $\lambda=1$. With these parameters, simulations became unstable for $Q/Q_{\rm max} \gtrsim 1.06$, confirming to good accuracy $Q_{\rm max}$ computed in the thin-wall approximation of Ref.~\cite{Hamada:2024pbs}. With $Q/Q_{\rm max}=1.07$, model B1 illustrates the behavior of Q-balls in the marginally unstable regime.

\begin{figure}[t]
    \centering
    \includegraphics[width=0.98\linewidth]{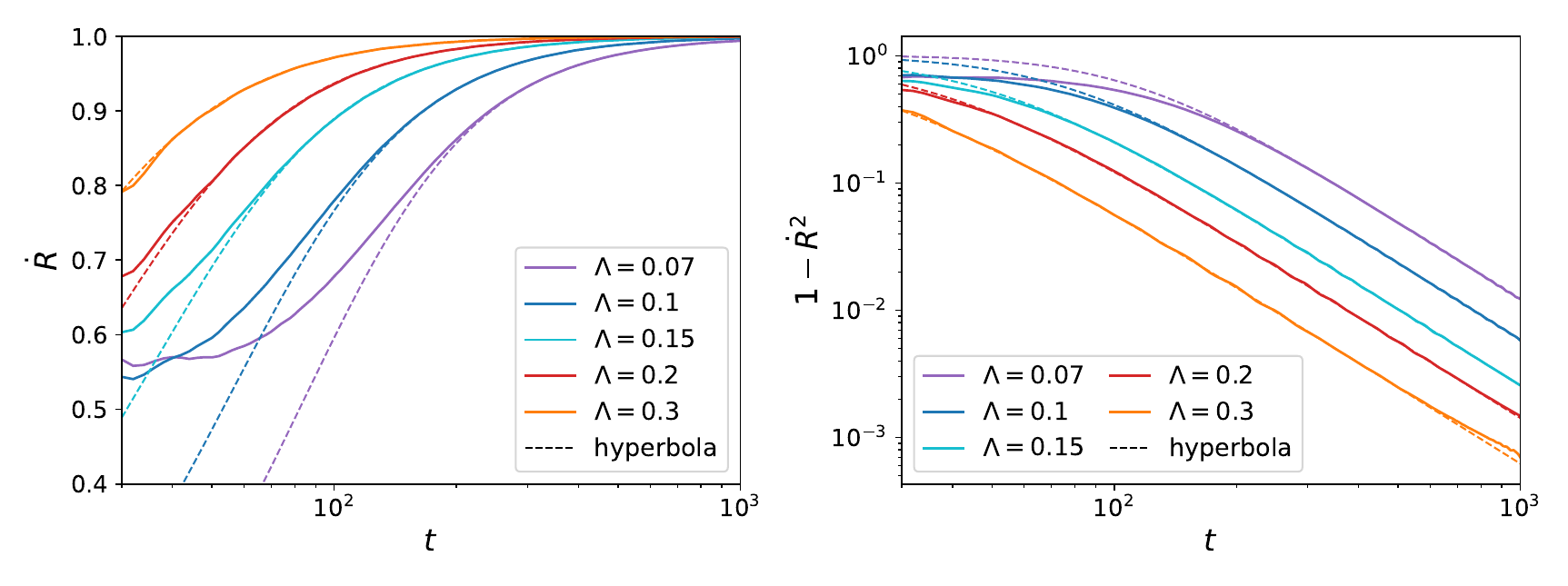}
    \caption{Wall speed $\dot R$ (left) and $1-\dot R^2$ (right) for runs A1--A5 with varying $\Lambda = 0.07$ (purple), $0.1$ (blue), $0.15$ (cyan), $0.2$ (red), and $0.3$ (orange). Numerical results are shown with solid lines and the fitted hyperbolic form of Eq.~\eqref{eq:hyperbola} shown with dashed lines. The axes of the right panel are logarithmic to highlight the convergence of the numerical and semi-analytical lines.}
    \label{fig:wallspeed}
\end{figure}

As Fig.~\ref{fig:wallspeed} shows, the wall velocity of these unstable Q-balls uniformly tends to the speed of light, and the corresponding wall trajectories for runs A1--A5 are numerically found to be well described by the hyperbola
\begin{equation}
    R(t) = \sqrt{R_0^2 + (t-t_0)^2}~,
    \label{eq:hyperbola}
\end{equation}
where the parameters $R_0$ and $t_0$ are fitted to each run. This form is reminiscent of the hyperbolic growth of runaway bubble walls in first order phase transitions~\cite{Coleman:1977py}, although the underlying mechanics are different. This similarity along with the negative energy density in the central region (see Sec.~\ref{ssec:qballexpansion}) lends credence to an imperfect analogy between these unstable Q-balls and first order phase transitions.

Moreover, the Lorentz factor derived from the measured wall speed fits the relativistic length contraction of the vacuum transition region, measured as the distance between $10\%$ and $90\%$ of the $\chi$ field value from the FV ($-\Lambda/2$) to TV ($v$). After the initial growth phase, the un-contracted width ({\it i.e.} measured width times $\gamma=(1-\dot{R}^2)^{-1/2}$)  stays constant within a few percent. This behavior is again reminiscent of bubble walls in a first order phase transition, which Lorentz contract as they accelerate~\cite{HAWKING198235}.

\begin{figure}[t]
    \centering
    \includegraphics[width=0.98\linewidth]{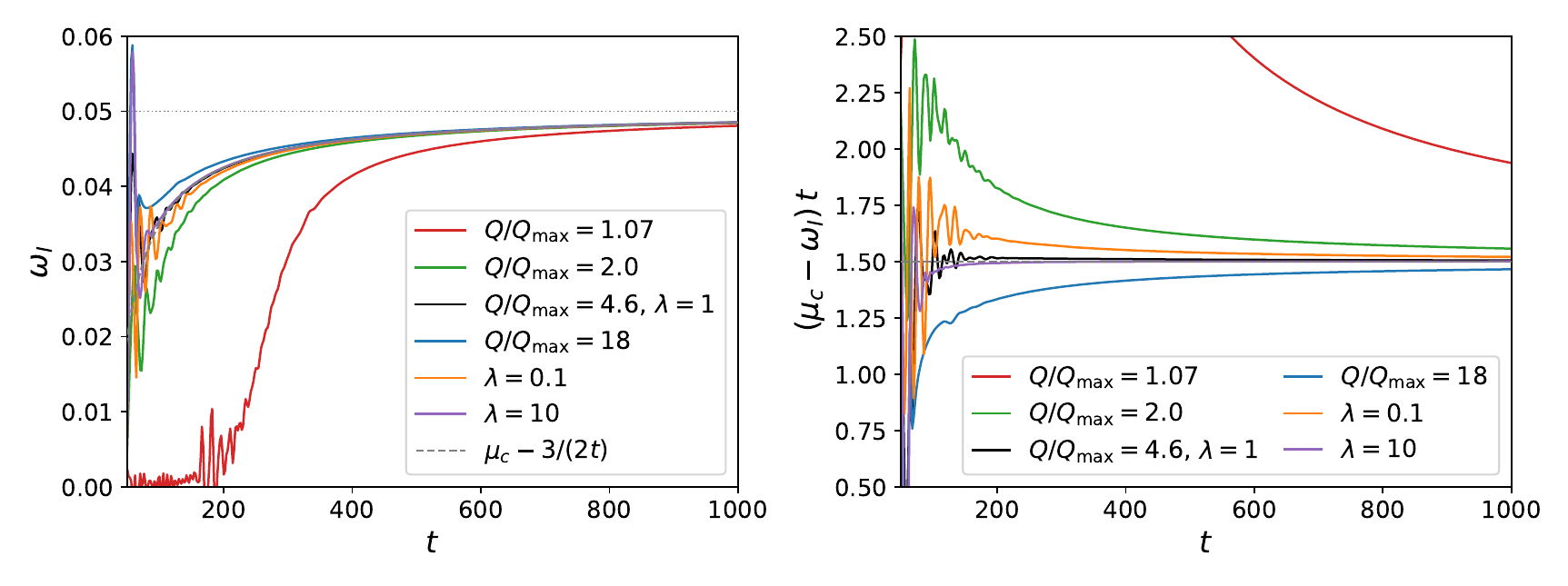}
    \caption{Growth rate $\omega_I$ at the center of the Q-ball $r=0$ (left), and $(\mu_c-\omega_I)t$ (right) showing the convergence to the analytic behavior. The various models shown have fixed $\Lambda=0.1$, with varying $Q/Q_{\rm max} = 1.07$ (red), $2.0$ (green), $4.6$ (black), and $18$ (blue), or varying $\lambda = 0.1$ (orange), $1$ (black), and $10$ (purple). The gray lines show the asymptotic growth rate $\mu_c$ (left) and the asymptotic value $(\mu_c - \omega_I) t \rightarrow 3/2$ (right).}
    \label{fig:omegaIscans}
\end{figure}

\begin{figure}[t]
    \centering
    \includegraphics[width=0.98\linewidth]{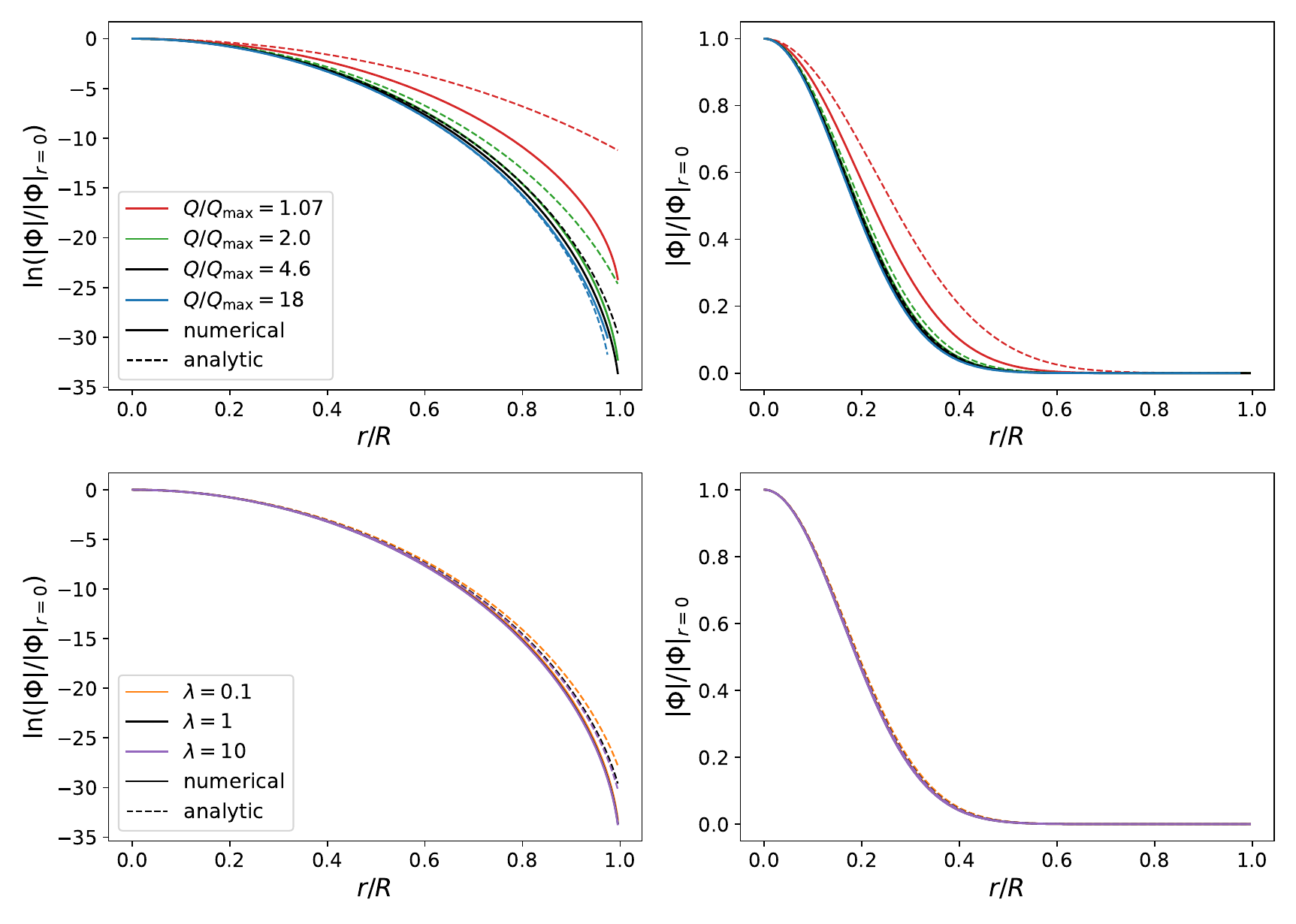}
    \caption{$|\Phi|$ profiles at $t=800$ for $\Lambda = 0.1$ against $r/R$ on logarithmic (left) and linear (right) vertical axes. \textbf{Top:} $Q/Q_{\rm max} = 1.07$ (red), $2.0$ (green), $4.6$ (black), and $18$ (blue) for fixed $\lambda=1$. \textbf{Bottom:} $\lambda = 0.1$ (orange), $1$ (black), and $10$ (purple) for fixed $Q/Q_{\rm max} = 4.6$. Solid lines show the numerical results and dashed lines show the analytic profile of Eq.~\eqref{eq:analyticphiprofile}, each normalized to its value at $r=0$.}
    \label{fig:besselprofilescans}
\end{figure}

While the effects of varying $\Lambda$ on the growth rate and profile can be significant, Figs.~\ref{fig:omegaIscans} and~\ref{fig:besselprofilescans} show that varying $Q/Q_{\rm max}$ (B models) and $\lambda$ (C models) can also alter the growth behavior. In Fig.~\ref{fig:omegaIscans}, we plot the variation of the central growth rate $\omega_I$ with these two parameters against the fiducial A2 model. In particular, the marginally unstable $Q/Q_{\rm max}=1.07$ model shows the greatest deviation from the analytically predicted behavior, taking the longest time to converge with the growth behavior exhibited in the other models. Likewise, the Q-ball profiles with varying $Q/Q_{\rm max}$ and $\lambda$ are plotted in Fig.~\ref{fig:besselprofilescans}. Once again, the marginally unstable model $Q/Q_{\rm max}=1.07$ shows the largest difference from the other models, as well as the analytically predicted profile. As $Q/Q_{\rm max}$ increases well above the instability threshold, the numerical simulations match more closely the analytic predictions of Sec.~\ref{ssec:spectral}. Compared to $\Lambda$ and $Q/Q_{\rm max}$, varying $\lambda$ seems to produce a very modest effect.

\begin{figure}[t]
    \centering
    \includegraphics[width=0.8\linewidth]{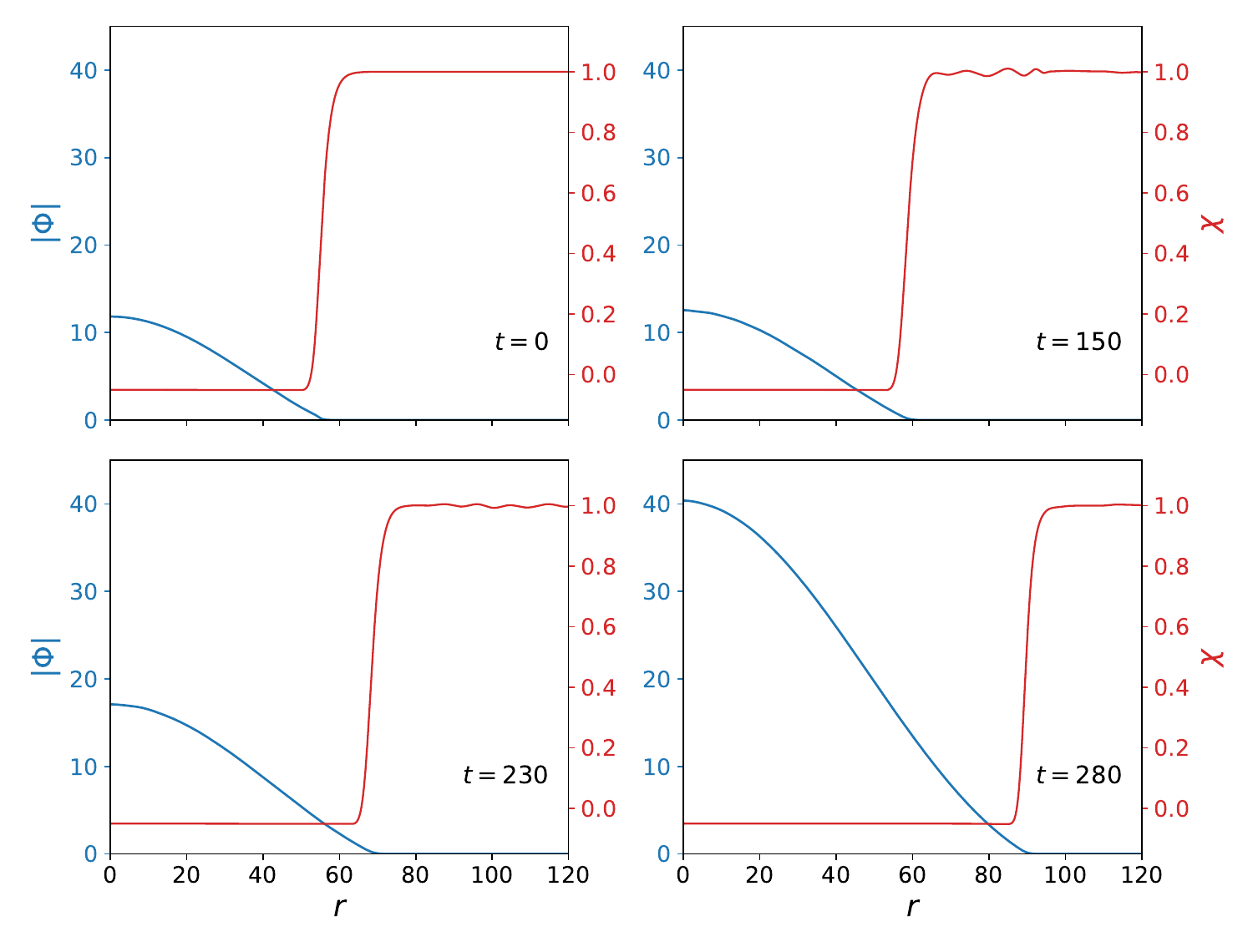}
    \caption{Early time evolution of the marginally unstable B1 simulation. The $|\Phi|$ (blue) and $\chi$ (red) profiles are shown at successive times $t = 0$, $150$, $230$, and $280$, displaying the slow onset followed by explosive growth of this model.}
    \label{fig:earlyevolution}
\end{figure}

The abnormal behavior of the marginally unstable B1 model can also be seen in its early time evolution, plotted in Fig.~\ref{fig:earlyevolution}. Although the onset of growth is delayed compared to other models, its slow progression is demonstrative of the nature of the instability. At time $t=0$, the model is initialized to the ``stable'' sinc function solution in Eq.~\eqref{eq:thickwall}. By $t=150$, there is almost no perceptible change except for some ripples in the $\chi$ profile, but at $t=230$ there is a noticeable increase in both the central value $|\Phi|$ and the radius. The exponential growth of $|\Phi|$ can be clearly seen in the $t=280$ panel, where the central $|\Phi|$ value has more than doubled in 50 time units, with the wall significantly pushed outward. From the spectral decomposition analysis of Sec.~\ref{ssec:spectral}, the growing modes exist in the idealized scenario where the FV stretches out to infinity. For the marginally unstable Q-ball, the radius is on the scale of $\sim \pi/\mu_c$. Thus, any growing modes initially supported by the finite Q-ball are expected to have $k \lesssim \mu_c$, corresponding to the slowest growth rates. Only when the radius has expanded significantly do faster growing modes ``fit'' within the FV of the Q-ball, and the expansion snowballs. The relatively large mismatch between the analytic analysis, which presumes that all growing modes are enabled at the start, and the numerical results of the B1 model can be explained by the slow activation of longer wavelength and faster growing modes.

\begin{figure}[t]
    \centering
    \includegraphics[width=0.98\linewidth]{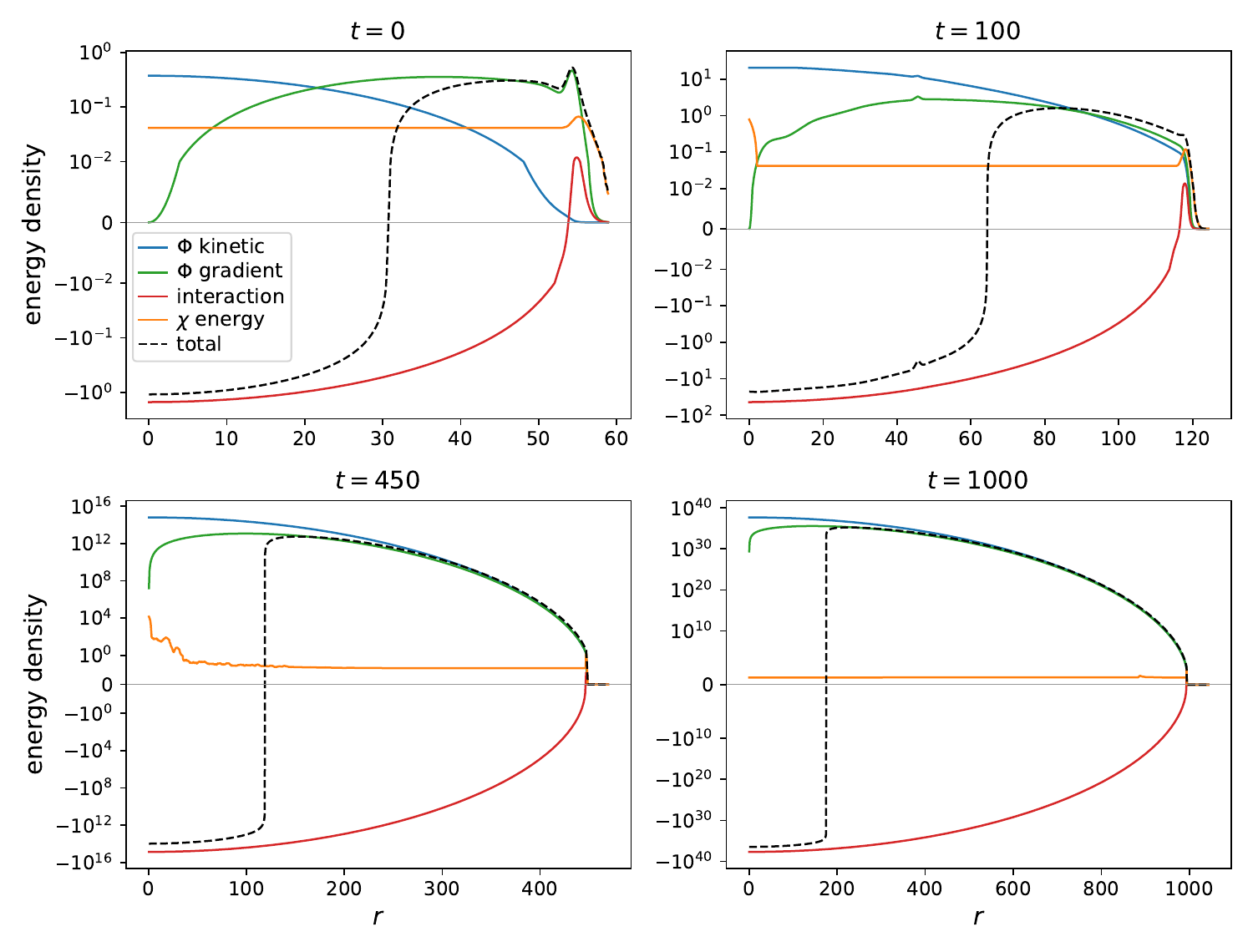}
    \caption{Energy density evolution of run A2 ($\Lambda = 0.1$, $Q/Q_{\rm max} = 4.6$) at successive times $t=0$, $100$, $450$, and $1000$. The total energy density is shown by the black dashed line, while the component terms are shown with solid lines: $\Phi$ kinetic term (blue), the $\Phi$ gradient term (green), total interaction term (red), and combined $\chi$ terms (orange). We vary the scale of the horizontal axis in accordance with the spatial expansion. The vertical axis is symmetric logarithmic to properly display the exponentially growing negative and positive energy regions.
    \label{fig:energyprofiles}}
\end{figure}

The evolution of the energy density of the fiducial A2 model shown in Fig.~\ref{fig:energyprofiles} also reflects this exponential growth. At time $t=0$, the central region up to $r=30$ has a negative energy density, in line with the ``reverse phase transition'' interpretation presented in Sec.~\ref{ssec:qballexpansion}. The energy density is a contest between the negative interaction energy (the size of the negative cubic term being roughly twice the value of the positive quartic term) which dominates in the central region, and the positive kinetic and gradient terms which dominate in the outer region. At later times, the magnitude of the energy density grows exponentially, while the central negative energy region expands slowly outwards. The positive energy density region reaches well inside the Q-ball, occupying most of the volume of the Q-ball. Although the transition of the $\chi$ value between its vacuum values defines the radius of the Q-ball, the much larger positive energy region effectively acts as the bubble wall in the ``reverse phase transition'' analogy. In contrast to the usual first order phase transition picture, the negative energy density of the ``truer'' vacuum grows its magnitude exponentially with time, and pumps an exorbitant amount of energy into the ``bubble wall''. 

Such an exponential polarization of energy density in two regions implies that this growth picture must eventually break down as gravitational effects become relevant. Additionally, a $|\Phi|^4$ term in the Lagrangian (see App.~\ref{sec:truevac}) could also inhibit the exponential growth of $|\Phi|$, although it may possibly continue to expand spatially.

\section{Conclusion}
\label{sec:Conclusion}

Unstable Q-balls expand endlessly with velocity approaching the speed of light. This is similar to a first order phase transition, with the vacuum energy transferred to the energy of the ``bubble wall'' region, which comes to occupy most of the Q-ball volume. Analogously, the collision of two expanding Q-balls could be expected to release large quantities of gravitational waves as the energy in these walls dissipates post-collision. However, since the energy of each Q-ball is conserved even as it expands, the energy density in the center becomes more negative to compensate. Thus unlike a normal phase transition, the ``vacuum energy'' difference grows exponentially while the negative energy region expands slowly outward. The exponential growth of the $\Phi$ field could eventually be limited by gravitational effects or a $|\Phi|^4$ interaction term. In this case, the spatial expansion of the Q-ball may also be altered.

We analyzed the Q-ball instability through spectral decomposition into growing and decaying modes, which are solutions of the EOM in the FV. Introducing a complex phase frequency allowed us to describe exponentially growing modes of unstable Q-balls. Resumming these modes, we obtained closed-form approximations for the growth rate and Q-ball profile.

In our simulations with cubic coupling $\Lambda=0.1$, the instability sets in at the maximum charge $Q \simeq 1.06\,Q_{\rm max}$, confirming to good accuracy the thin-wall maximum charge formula of Ref.~\cite{Hamada:2024pbs}. For most of the simulations, the growth rate and Q-ball profile conform well to our spectral decomposition analysis, with slow but steady convergence to the predicted behavior in the marginally unstable model. As the charge ratio $Q/Q_{\rm max}$ is increased further into the unstable regime, the late time profiles and growth rate are in agreement with our analytical formula. Both of these quantities are shown to depend strongly on the cubic coupling $\Lambda$, but only negligibly on the coupling $\lambda$.

Unless the initial density of these unstable Q-balls is very sparse, these expanding solitons could have covered the entire space in the early Universe, resulting in an unusual and unique cosmology. Due to the large energy densities involved, the early Universe could become turbulent in the aftermath of expanding soliton collisions, eventually settling down into a nearly uniform background field. During this phase, a sizeable stochastic gravitational wave background may be generated. We leave the exploration of cosmological consequences of these expanding Q-balls to future work.

\section*{Acknowledgements}
\addcontentsline{toc}{section}{Acknowledgements}

The authors thank Y. Hamada for extensive discussions.
P.L. is supported by KIAS Individual Grant 6G097701.
The work of K.K. is supported by KIAS Individual Grants, Grant No. 090901.   
T.H.K. is supported by a KIAS Individual Grant PG095202 at Korea Institute for Advanced Study.
The numerical simulations and analysis were assisted by Claude AI.

\appendix

\section{True vacuum stability}
\label{sec:truevac}

The introduction of the cubic interaction to the original FLS Lagrangian could induce an instability in the TV (besides the instability of the Q-ball). As mentioned in Ref.~\cite{Hamada:2024pbs}, the condition
\aln{m_\Phi^2 = \Lambda v+\kappa v^2>0
} 
is necessary to avoid a nonzero vacuum expectation value for $\Phi$ in the TV.

However, the vacuum $(\chi,\Phi)=(v,0)$ that we focus on is actually not a global minimum of the tree-level potential. In the field region $-\frac{\Lambda}{\kappa}<\chi<0$ (with $\Lambda/\kappa>0$), the potential is unbounded in the $\Phi$ direction. This instability can be stabilized by simply adding a $(\Phi^*\Phi)^2$ term in the potential or by the corrections of $\chi$-loops. Furthermore, even if the potential is not bounded below, the tunneling rate can be negligibly small, and the expanding solitons described in this work could swallow up the vacuum $(\chi,\Phi)=(v,0)$ first. More detailed analysis is left for future investigation.

\section{Dimensionless Units}
\label{sec:dimlessunits}

The parameter scaling of our solutions can be made more explicit through the use of dimensionless units. We can reduce the four parameters of the Lagrangian~\eqref{eq:lagrangian}, $\Lambda$, $\kappa$, $\lambda$, and $v$, two scalar fields $\chi$ and $\Phi$, and position $x$ to five quantities: dimensionless coordinates $\tilde{x}^\mu = \sqrt{\kappa} v x^\mu$, dimensionless fields $\tilde{\chi} = \chi / v$, $\tilde{\Phi} = \Phi / v$, and dimensionless parameters $\tilde{\Lambda} = \Lambda / \kappa v$, $\tilde{\lambda} = \lambda / \kappa$. With these substitutions, the action becomes 
\begin{equation}
    S = \frac{1}{\kappa} \int d^4 \tilde{x} \left[ \frac{1}{2} (\tilde{\partial}_\mu \tilde{\chi})^2 + |\tilde{\partial}_\mu \tilde{\Phi}|^2 - \frac{\tilde{\lambda}}{24} ( \tilde{\chi}^2 - 1 )^2 - \tilde{\Lambda}\tilde{\chi}|\tilde{\Phi}|^2 - \tilde{\chi}^2 |\tilde{\Phi}|^2 \right],
\end{equation}
so we need to consider only $\tilde{\lambda}$ and $\tilde{\Lambda}$ as independent parameters in numerically solving the Q-ball EOM for dimensionless fields. The dimensionless version of Eqs.~\eqref{eq:EOM} is
\begin{subequations}
\begin{align}
    &\frac{1}{\tilde{r}^2} \frac{\partial}{\partial \tilde{r}} \left(\tilde{r}^2 \frac{\partial \tilde{\chi}}{\partial \tilde{r}} \right) - \frac{\partial^2 \tilde{\chi}}{\partial \tilde{t}^2} - \frac{\tilde{\lambda}}{6}\tilde{\chi}\left(\tilde{\chi}^2 - 1\right) - \tilde{\Lambda} |\tilde{\Phi}|^2 - 2 \tilde{\chi} |\tilde{\Phi}|^2 = 0 \, , \\
    &\frac{1}{\tilde{r}^2} \frac{\partial}{\partial \tilde{r}} \left(\tilde{r}^2 \frac{\partial \tilde{\Phi}}{\partial \tilde{r}} \right) - \frac{\partial^2 \tilde{\Phi}}{\partial \tilde{t}^2} - (\tilde{\Lambda} \tilde{\chi} + \tilde{\chi}^2) \tilde{\Phi} = 0 \, , 
\end{align}
\label{eq:EOMdimless}%
\end{subequations}
and its stationary version can be obtained by setting $\tilde{\Phi} = \tilde{\phi} e^{-i \tilde{\omega} \tilde{t}}/\sqrt{2}$, with $\tilde{\omega} = \omega / \sqrt{\kappa}v$. The obtained solution can be readily converted to physical fields and variables once we select $\kappa$ and $v$. This dimensionless normalization is also implemented in Ref.~\cite{Heeck:2023idx}, where the cubic interaction is not considered.

The dimensionless masses of the dimensionless fields are $\tilde{m}_\chi^2 = \tilde{\lambda}/3 = m_\chi^2 / \kappa v^2$ and $\tilde{m}_\Phi^2 = \tilde{\Lambda} + 1 = m_\Phi^2 / \kappa v^2$. The charge is
\begin{equation}
    \tilde{Q} = 4\pi \tilde{\omega}_R \int^\infty_0 \tilde{r}^2 d\tilde{r} \tilde{\phi}^2 (\tilde{r}) = \kappa 4\pi \omega_R \int^\infty_0 r^2 dr \phi^2(r) = \kappa Q
\end{equation}
and the energy is
\begin{equation}
    \tilde{E} = \int d^3 \tilde{x} \left[\frac{1}{2} (\partial_{\tilde{t}} \tilde{\chi})^2 + \frac{1}{2} |\tilde{\vec{\nabla}} \tilde{\chi}|^2 + |\partial_{\tilde{t}} \tilde{\Phi}|^2 + |\tilde{\vec{\nabla}} \tilde{\Phi}|^2 + \frac{\tilde{\lambda}}{24} (\tilde{\chi}^2-1)^2 + \tilde{\Lambda}\tilde{\chi}|\tilde{\Phi}|^2 + \tilde{\chi}^2 |\tilde{\Phi}|^2 \right] = \frac{\sqrt{\kappa}}{v} E.
\end{equation}
Note that several important ratios are the same in physical and dimensionless units, e.g. $\tilde{E}/\tilde{Q}\tilde{m}_\Phi = E/Qm_\Phi$, and $\tilde{\omega}/\tilde{m}_\Phi = \omega/m_\Phi$. Although we find it clearer to use the original dimensionful parameters in the analytical analysis, the dimensionless parameters are well-suited for numerical analysis and are shown in the figures in the main text.

\section{Numerical Modeling of Q-Ball Growth}
\label{sec:numerical}

Here we explain the details of our numerical analysis. For the simulations, we use the dimensionless units described in Appendix~\ref{sec:dimlessunits}, setting $\kappa = v = 1$ and redefining model parameters. The remainder of this section is written in dimensionless units, with tildes dropped. The two remaining parameters are the cubic $\Lambda$ coupling between scalars and $\lambda$ in the $U(\chi)$ potential. Three series of simulations were run with parameters shown in Tab.~\ref{tab:runs}. The first series fixed $\lambda = 1$ and $Q/Q_{\rm max} = 4.6$ while scanning over $\Lambda = 0.07$--$0.3$, corresponding to mass parameters $\mu_c = \Lambda/2 = 0.035$--$0.15$. The second fixed $\lambda=1$ and $\Lambda = 0.1$ while varying $Q/Q_{\rm max}$ from $1.07$ to $18$, and the third varied $\lambda = 0.1$--$10$ for fixed $Q/Q_{\rm max}$ and $\Lambda$.

We evolve $\Phi(r,t)$ and $\chi(r,t)$ according to Eq.~\eqref{eq:EOMdimless}. The fields are discretized on a uniform radial grid with cell-centered points, $r_i = (i+\tfrac{1}{2})\Delta r$, in order to avoid singular behavior at the origin $r=0$. Radial derivatives are computed using a fourth-order central difference formula, and reflecting Neumann boundary conditions are imposed at both boundaries for both fields, i.e. $\partial_r\Phi = \partial_r\chi = 0$. Since the Q-ball solution is growing, the box size $L = 1100$ is set such that the edge of the Q-ball solution fits comfortably within the box for all runs up to $t = 1000$. In practice, we ensure that there is a small TV region at the end of the simulation where the field $\Phi \approx 0$ is exponentially suppressed and $\chi \simeq v$.

The $\Phi$-$\chi$ coupling terms in the $\chi$ EOM result in an oscillation frequency $\Omega = \sqrt{2}|\Phi|$ about the FV value $\chi = -\Lambda/2$. Although an explicit integration can be stabilized for small time steps $\Delta t < 2/\Omega$, the exponential growth of $|\Phi|$ makes any such scheme unsustainable at late times. To bypass this constraint, a semi-implicit operator-splitting (IMEX) method is used implementing Strang splitting~\cite{1968SJNA....5..506S}. First, $\Phi$ and $d\Phi/dt$ are explicitly half-stepped with initial values, and $d\chi/dt$ is half-stepped with the non-coupling terms in Eq.~\eqref{eq:EOMdimless}.
Then since $\chi$ is presumably oscillatory, the phase of the oscillation (rather than $\chi$ directly) is full-stepped using the intermediate values, followed by another half step in $\Phi$, $d\Phi/dt$, and $d\chi/dt$ performed according to the updated values. A Yoshida composition~\cite{1990PhLA..150..262Y} is then applied to this grouping with weights $1.35, -1.70, 1.35$ to improve the accuracy to $\mathcal{O}(\Delta t^4)$.

The initial profile is set to the ``stable'' Q-ball solution approximated by Eq.~\eqref{eq:thickwall}. To this sinc solution in the bulk, we smoothly attach an exterior decaying exponential $e^{-m_\Phi (r-R_\Lambda)}$, with $m_\Phi = \sqrt{\Lambda v + \kappa v^2}$ the TV mass. Given this $\Phi$, the initial $\chi$ profile is obtained by solving the static $\chi$ equation as a boundary-value problem via Eq.~\eqref{eq:QballEOM}, and the initial time derivatives mimic those of a uniformly rotating Q-ball (no initial amplitude growth): $\dot{\Phi}(r,0) = -i\omega_{R,0}\Phi(r,0)$ and $\dot{\chi}(r,0) = 0$. Thus, we start by simulating a ``stable'' configuration without any initial kicks to artificially generate an instability.

To track the accuracy of the simulation, conserved quantities are not appropriate with an exponentially growing solution, as round-off errors eventually dominate even when the simulation is still valid. Instead, we compare each simulation run to one with a doubled time step, and another with doubled grid spacing. The fractional difference of $|\Phi|$ between simulations is then averaged over the bulk region away from the boundary, and the simulation is stopped if this difference surpasses $0.1$. In all simulation runs of Tab.~\ref{tab:runs}, the fractional differences for the time step never exceed $1.3\times10^{-8}$ and for the grid spacing, $6.2\times10^{-5}$ before completing at $t=1000$. Since the actual numerical error is likely smaller than this difference, it is negligible in the bulk.

In the approximate analytic solution for a stable Q-ball, Eq.~\eqref{eq:thickwall}, the exact boundary of the Q-ball is set to $\pi/\omega_{\Lambda}$ when $\Phi=0$. However, in more accurate numerical solutions, the $\Phi$ value asymptotes to $0$ and does not cut off abruptly. As an appropriate numerical definition of the Q-ball radius, we take it at the point where $\chi= 1/2(v-\Lambda/2)$, halfway between the central value $-\Lambda/2$ and the TV value $v$ outside. 

For a uniformly rotating field, Eq.~\eqref{eq:Qthinwall} gives $Q = 2\omega_R\int d^3x\,|\Phi|^2$. In the numerical simulation, this phase frequency $\omega_R$ is found to be spatially dependent, where a phase difference initially builds up between the central region and the region near the wall, and subsequently untwists. However, the overall magnitude of $\omega_R$ is still informative so the average phase frequency of the whole Q-ball is computed by inverting the previous relation,
\begin{equation}
    \omega_R(t) = \frac{Q}{2\int d^3x\,|\Phi(r,t)|^2}~, \label{eq:omegaRavg}
\end{equation}
where $Q$ is the conserved charge computed on the initial configuration. For direct comparison with the $\omega_I = \mu_c - 3/(2t)$ behavior predicted by the analytic approximation, we measure the growth rate $\omega_I$ at the center instead of an averaged quantity,
\begin{equation}
    \omega_I(t) = \frac{d}{dt}\ln|\Phi(0,t)|~,
\end{equation}
with the growth rate fit over a time window of 20 units to filter out oscillations. When comparing profiles, we normalize $|\Phi(r,t)|$ to its central value $|\Phi(0,t)|$, removing the overall growth factor and highlighting the evolution of the profile shape. In Figs.~\ref{fig:besselprofiletimes},~\ref{fig:besselprofilelambda}, and~\ref{fig:besselprofilescans}, $r$ is also scaled by $R(t)$ so that the wall sits at $r/R = 1$.



\renewcommand{\bibsection}{\section*{\refname}\addcontentsline{toc}{section}{\refname}}
\bibliographystyle{JHEP}
\bibliography{qballs}

@article{Heeck:2023idx,
    author = "Heeck, Julian and Sokhashvili, Mikheil",
    title = "{Revisiting the Friedberg\textendash{}Lee\textendash{}Sirlin soliton model}",
    eprint = "2303.09566",
    archivePrefix = "arXiv",
    primaryClass = "hep-ph",
    doi = "10.1140/epjc/s10052-023-11710-9",
    journal = "Eur. Phys. J. C",
    volume = "83",
    number = "6",
    pages = "526",
    year = "2023"
}

@article{Lu:2022jnp,
    author = "Lu, Philip and Kawana, Kiyoharu and Kusenko, Alexander",
    title = "{Late-forming primordial black holes: Beyond the CMB era}",
    eprint = "2210.16462",
    archivePrefix = "arXiv",
    primaryClass = "astro-ph.CO",
    doi = "10.1103/PhysRevD.107.103037",
    journal = "Phys. Rev. D",
    volume = "107",
    number = "10",
    pages = "103037",
    year = "2023"
}

@article{Kawana:2022lba,
    author = "Kawana, Kiyoharu and Lu, Philip and Xie, Ke-Pan",
    title = "{First-order phase transition and fate of false vacuum remnants}",
    eprint = "2206.09923",
    archivePrefix = "arXiv",
    primaryClass = "astro-ph.CO",
    doi = "10.1088/1475-7516/2022/10/030",
    journal = "JCAP",
    volume = "10",
    pages = "030",
    year = "2022"
}

@article{Hong:2020est,
    author = "Hong, Jeong-Pyong and Jung, Sunghoon and Xie, Ke-Pan",
    title = "{Fermi-ball dark matter from a first-order phase transition}",
    eprint = "2008.04430",
    archivePrefix = "arXiv",
    primaryClass = "hep-ph",
    doi = "10.1103/PhysRevD.102.075028",
    journal = "Phys. Rev. D",
    volume = "102",
    number = "7",
    pages = "075028",
    year = "2020"
}

@article{Kawana:2021tde,
    author = "Kawana, Kiyoharu and Xie, Ke-Pan",
    title = "{Primordial black holes from a cosmic phase transition: The collapse of Fermi-balls}",
    eprint = "2106.00111",
    archivePrefix = "arXiv",
    primaryClass = "astro-ph.CO",
    doi = "10.1016/j.physletb.2021.136791",
    journal = "Phys. Lett. B",
    volume = "824",
    pages = "136791",
    year = "2022"
}

@article{Friedberg:1976me,
    author = "Friedberg, R. and Lee, T. D. and Sirlin, A.",
    title = "{Class of Scalar-Field Soliton Solutions in Three Space Dimensions}",
    reportNumber = "CO-2271-71",
    doi = "10.1103/PhysRevD.13.2739",
    journal = "Phys. Rev. D",
    volume = "13",
    pages = "2739--2761",
    year = "1976"
}

@article{Coleman:1985ki,
    author = "Coleman, Sidney R.",
    title = "{Q-balls}",
    reportNumber = "HUTP-85/A050",
    doi = "10.1016/0550-3213(86)90520-1",
    journal = "Nucl. Phys. B",
    volume = "262",
    number = "2",
    pages = "263",
    year = "1985",
    note = "[Addendum: Nucl.Phys.B 269, 744 (1986)]"
}

@article{Kusenko:1997si,
    author = "Kusenko, Alexander and Shaposhnikov, Mikhail E.",
    title = "{Supersymmetric Q balls as dark matter}",
    eprint = "hep-ph/9709492",
    archivePrefix = "arXiv",
    reportNumber = "CERN-TH-97-259",
    doi = "10.1016/S0370-2693(97)01375-0",
    journal = "Phys. Lett. B",
    volume = "418",
    pages = "46--54",
    year = "1998"
}

@article{Lee:1991ax,
    author = "Lee, T. D. and Pang, Y.",
    editor = "Ren, Hai-Cang and Pang, Yang",
    title = "{Nontopological solitons}",
    reportNumber = "CU-TP-506",
    doi = "10.1016/0370-1573(92)90064-7",
    journal = "Phys. Rept.",
    volume = "221",
    pages = "251--350",
    year = "1992"
}

@article{Coleman:1977py,
    author = "Coleman, Sidney R.",
    title = "{The Fate of the False Vacuum. 1. Semiclassical Theory}",
    reportNumber = "HUTP-77-A004",
    doi = "10.1103/PhysRevD.16.1248",
    journal = "Phys. Rev. D",
    volume = "15",
    pages = "2929--2936",
    year = "1977",
    note = "[Erratum: Phys.Rev.D 16, 1248 (1977)]"
}

@article{Hamada:2024pbs,
    author = "Hamada, Yu and Kawana, Kiyoharu and Kim, TaeHun and Lu, Philip",
    title = "{Q-balls in the presence of attractive force}",
    eprint = "2407.11115",
    archivePrefix = "arXiv",
    primaryClass = "hep-ph",
    reportNumber = "DESY-24-102",
    doi = "10.1007/JHEP08(2024)242",
    journal = "JHEP",
    volume = "08",
    pages = "242",
    year = "2024"
}

@article{Xie:2024mxr,
    author = "Xie, Ke-Pan",
    title = "{Revisiting the fermion-field nontopological solitons}",
    eprint = "2405.01227",
    archivePrefix = "arXiv",
    primaryClass = "hep-ph",
    doi = "10.1007/JHEP09(2024)077",
    journal = "JHEP",
    volume = "09",
    pages = "077",
    year = "2024"
}

@article{Lee:1986ts,
    author = "Lee, T. D.",
    editor = "Ren, Hai-Cang and Pang, Yang",
    title = "{Soliton Stars and the Critical Masses of Black Holes}",
    reportNumber = "CU-TP-354",
    doi = "10.1103/PhysRevD.35.3637",
    journal = "Phys. Rev. D",
    volume = "35",
    pages = "3637",
    year = "1987"
}

@article{Rosen:1968mfz,
    author = "Rosen, Gerald",
    title = "{Particlelike Solutions to Nonlinear Complex Scalar Field Theories with Positive-Definite Energy Densities}",
    doi = "10.1063/1.1664693",
    journal = "J. Math. Phys.",
    volume = "9",
    pages = "996",
    year = "1968"
}

@article{DiPrisco:1991jb,
    author = "Di Prisco, A. and Herrera, L. and Esculpi, M.",
    title = "{Selfsimilar scalar soliton stars in the thin wall approximation}",
    doi = "10.1103/PhysRevD.44.2286",
    journal = "Phys. Rev. D",
    volume = "44",
    pages = "2286--2294",
    year = "1991"
}

@article{Seidel:1991zh,
    author = "Seidel, E. and Suen, W. M.",
    title = "{Oscillating soliton stars}",
    doi = "10.1103/PhysRevLett.66.1659",
    journal = "Phys. Rev. Lett.",
    volume = "66",
    pages = "1659--1662",
    year = "1991"
}

@article{Ansari:2023cay,
    author = "Ansari, Arhum and Singh Bhandari, Lalit and Thalapillil, Arun M.",
    title = "{Q-balls in the sky}",
    eprint = "2302.11590",
    archivePrefix = "arXiv",
    primaryClass = "hep-ph",
    doi = "10.1103/PhysRevD.109.023003",
    journal = "Phys. Rev. D",
    volume = "109",
    number = "2",
    pages = "023003",
    year = "2024"
}

@article{McDonald:2025rfm,
    author = "McDonald, John",
    title = "{Superheavy Q-Balls and Cosmology}",
    eprint = "2508.08931",
    archivePrefix = "arXiv",
    primaryClass = "hep-ph",
    doi = "10.1088/1475-7516/2026/04/050",
    journal = "JCAP",
    volume = "04",
    pages = "050",
    year = "2026"
}

@article{Bai:2022kxq,
    author = "Bai, Yang and Lu, Sida and Orlofsky, Nicholas",
    title = "{Origin of nontopological soliton dark matter: solitosynthesis or phase transition}",
    eprint = "2208.12290",
    archivePrefix = "arXiv",
    primaryClass = "hep-ph",
    doi = "10.1007/JHEP10(2022)181",
    journal = "JHEP",
    volume = "10",
    pages = "181",
    year = "2022"
}

@article{Kim:2025gck,
    author = "Kim, TaeHun and Lu, Philip and Takhistov, Volodymyr",
    title = "{Unified gas heating constraints on extended dark matter compact objects}",
    eprint = "2508.18344",
    archivePrefix = "arXiv",
    primaryClass = "hep-ph",
    reportNumber = "KEK-QUP-2025-0018, KEK-TH-2748",
    doi = "10.1088/1475-7516/2026/01/028",
    journal = "JCAP",
    volume = "01",
    pages = "028",
    year = "2026"
}

@ARTICLE{1990PhLA..150..262Y,
       author = {{Yoshida}, Haruo},
        title = "{Construction of higher order symplectic integrators}",
      journal = {Phys. Lett. A},
         year = 1990,
        month = nov,
       volume = {150},
       number = {5-7},
        pages = {262-268},
          doi = {10.1016/0375-9601(90)90092-3},
       adsurl = {https://ui.adsabs.harvard.edu/abs/1990PhLA..150..262Y}
}

@ARTICLE{1968SJNA....5..506S,
       author = {{Strang}, Gilbert},
        title = "{On the Construction and Comparison of Difference Schemes}",
      journal = {SIAM J. Numer. Anal.},
         year = 1968,
        month = sep,
       volume = {5},
       number = {3},
        pages = {506-517},
          doi = {10.1137/0705041},
       adsurl = {https://ui.adsabs.harvard.edu/abs/1968SJNA....5..506S}
}

@article{Kusenko:1997hj,
    author = "Kusenko, Alexander",
    title = "{Phase transitions precipitated by solitosynthesis}",
    eprint = "hep-ph/9705361",
    archivePrefix = "arXiv",
    reportNumber = "CERN-TH-97-106",
    doi = "10.1016/S0370-2693(97)00700-4",
    journal = "Phys. Lett. B",
    volume = "406",
    pages = "26--33",
    year = "1997"
}

@article{Metaxas:2000qf,
    author = "Metaxas, D.",
    title = "{Nontopological solitons as nucleation sites for cosmological phase transitions}",
    eprint = "hep-ph/0009225",
    archivePrefix = "arXiv",
    reportNumber = "CCNY-HEP-00-5",
    doi = "10.1103/PhysRevD.63.083507",
    journal = "Phys. Rev. D",
    volume = "63",
    pages = "083507",
    year = "2001"
}

@article{Pearce:2012jp,
    author = "Pearce, Lauren",
    title = "{Solitosynthesis induced phase transitions}",
    eprint = "1202.0873",
    archivePrefix = "arXiv",
    primaryClass = "hep-ph",
    doi = "10.1103/PhysRevD.85.125022",
    journal = "Phys. Rev. D",
    volume = "85",
    pages = "125022",
    year = "2012"
}

@article{Croon:2019rqu,
    author = "Croon, Djuna and Kusenko, Alexander and Mazumdar, Anupam and White, Graham",
    title = "{Solitosynthesis and Gravitational Waves}",
    eprint = "1910.09562",
    archivePrefix = "arXiv",
    primaryClass = "hep-ph",
    doi = "10.1103/PhysRevD.101.085010",
    journal = "Phys. Rev. D",
    volume = "101",
    number = "8",
    pages = "085010",
    year = "2020"
}

@article{HAWKING198235,
title = {Supercooled phase transitions in the very early universe},
journal = {Phys. Lett. B},
volume = {110},
number = {1},
pages = {35-38},
year = {1982},
issn = {0370-2693},
doi = {https://doi.org/10.1016/0370-2693(82)90946-7},
url = {https://www.sciencedirect.com/science/article/pii/0370269382909467},
author = {S.W. Hawking and I.L. Moss}
}

@article{Lee:1988ag,
    author = "Lee, Ki-Myeong and Stein-Schabes, Jaime A. and Watkins, Richard and Widrow, Lawrence M.",
    title = "{Gauged Q Balls}",
    reportNumber = "FERMILAB-PUB-88-139-A",
    doi = "10.1103/PhysRevD.39.1665",
    journal = "Phys. Rev. D",
    volume = "39",
    pages = "1665",
    year = "1989"
}

@article{Kusenko:1997zq,
    author = "Kusenko, Alexander",
    title = "{Solitons in the supersymmetric extensions of the standard model}",
    eprint = "hep-ph/9704273",
    archivePrefix = "arXiv",
    reportNumber = "CERN-TH-97-070, CERN-TH-97-70",
    doi = "10.1016/S0370-2693(97)00584-4",
    journal = "Phys. Lett. B",
    volume = "405",
    pages = "108",
    year = "1997"
}

\end{document}